\documentclass[preprintnumbers,superscriptaddress,showkeys,byrevtex]{revtex4}
\usepackage{amsmath,amsfonts,amssymb,amscd,amsxtra,amsthm}
\usepackage{graphicx}
\usepackage{epstopdf}
\usepackage{bm}
\usepackage{feynmp}
\usepackage{feynmp-auto}
\usepackage{orcidlink}
\usepackage{stackengine}
\usepackage{subcaption}
\usepackage{tikz-feynman}
\usepackage{pgfplots}
\usepgflibrary{plotmarks}
\usepackage{multirow}
\begin{document}
\preprint{PKNU-NuHaTh-2026}
\title{Hadronic production of the $\phi$-meson in $\pi^- p\to\phi n$ near threshold}
%--------------------------------------------------
\author{Dayoung Lee\,\orcidlink{0009-0000-4828-3546}}
%\email[E-mail: ]{ldyoung0421@gmail.com}
\affiliation{Department of Physics, Pukyong National University (PKNU), Busan 48513, Korea}
%--------------------------------------------------
\author{K. P. Khemchandani\,\orcidlink{0000-0003-2686-5419}}
%\email[E-mail: ]{kanchan.khemchandani@unifesp.br}
\affiliation{Departamento de C\^iencias Exatas e da Terra, Universidade Federal de S\~ao Paulo,
Campus Diadema, Rua Prof. Artur Riedel, 275, Jd. Eldorado, 09972-270, Diadema, SP, Brazil}
%--------------------------------------------------
\author{A. Mart\'inez Torres\,\orcidlink{0000-0002-3656-5834}}
%\email[E-mail: ]{amartine@if.usp.br}
\affiliation{Instituto de F\'isica, Universidade de S\~ao Paulo, C.P. 66318, 05315-970 S\~ao Paulo, SP, Brazil}
%--------------------------------------------------
\author{Sang-Ho Kim\,\orcidlink{0000-0001-6181-5930}}
%\email[E-mail: ]{sangho.kim@ssu.ac.kr}
\affiliation{Department of Physics and Origin of Matter and Evolution of Galaxies
(OMEG) Institute, Soongsil University, Seoul 06978, Korea}
%------------------------------------------------------------------------------------------
\author{Jung Keun Ahn\,\orcidlink{0000-0002-5795-2243}}
%\email[E-mail: ]{ahnjk@korea.ac.kr}
\affiliation{Department of Physics, Korea University, Seoul 02841, Korea}
%-------------------------------------------------
\author{Seung-il Nam\,\orcidlink{0000-0001-9603-9775}}
\email[Corresponding author: ]{sinam@pknu.ac.kr}
\affiliation{Department of Physics, Pukyong National University (PKNU), Busan 48513, Korea}
\affiliation{Asia Pacific Center for Theoretical Physics (APCTP), Pohang 37673, Korea}
%--------------------------------------------------
\date{\today}
\begin{abstract}
We investigate the reaction mechanism of $\pi^- p\to\phi n$ from threshold to excitation energies of a few GeV within an effective Lagrangian approach. The model includes the $s$- and $u$-channel nucleon and nucleon-resonance contributions, the hidden-strangeness pentaquark candidate $P_s(2080)$ generated in vector-meson-baryon dynamics, the $t$-channel $\rho$, $b_1$, and effective pion-exchange mechanisms. Reggeized propagators are used for the high-energy behavior of the $t$-channel amplitudes, while phenomenological hadronic form factors account for the finite size of the interacting hadrons. The relative signs between the reaction mechanisms, which are not fixed by the available couplings, are determined from the total cross-section data. The low-energy enhancement of the total cross section is mainly driven by subthreshold $N^*$ states coupled strongly to the $\phi N$ channel, whereas the forward-angle behavior at higher energies is controlled by the Reggeized effective pion exchange. We examine the contributions of the established $N^*(2120)$ and $N^*(2190)$ resonances to the structure around $E_{\rm cm}=2.15$ GeV and further explore whether it can be better described by an additional $N^*(2150)$ contribution with several possible spin-parity assignments. The same resonance hypothesis is confronted with the existing $\gamma p\to\phi p$ photoproduction results. The combined analysis indicates that improved pion-induced data, especially differential cross sections and spin-density matrix elements near threshold, would provide a stringent test of hidden-strangeness baryon dynamics, the effective pion-exchange mechanism, and possible missing $N^*$ states.
\end{abstract}
\maketitle
%--------------------------------------------------
\section{Introduction}
%--------------------------------------------------
The production of the $\phi(1020)$ meson in reactions induced by nonstrange hadrons provides a sensitive probe of hidden-strangeness dynamics in baryons. Since the physical $\phi$-meson is predominantly an $s\bar{s}$ vector meson, its direct coupling to nonstrange hadronic channels is expected to be suppressed by the Okubo-Zweig-Iizuka (OZI) rule~\cite{Okubo:1963fa,Zweig:1964jf,Iizuka:1966fk}. A measurable $\phi N$ signal in pion-induced reactions can therefore contain information on reaction mechanisms that are difficult to isolate in ordinary nonstrange channels, including meson-cloud effects, hidden-strangeness components of nucleon resonances, and dynamically
generated baryonic states.

The reaction $\pi^- p\to\phi n$ is particularly useful in this respect because it has a purely hadronic entrance channel and is complementary to $\phi$ photoproduction. Existing measurements of total and differential cross sections were performed mainly with limited statistics and cover restricted kinematic regions~\cite{Courant:1977,Dahl:1967,Boyd:1968,Bollini:1969,Ayres:1974,Cohen:1977}. A new high-statistics measurement of this reaction with pion beams of momenta below 2.4 GeV/$c$ is planned at the J-PARC high-momentum beam line (E95)~\cite{Ishikawa:2026}, which makes a theoretical analysis of the near-threshold region timely. Nevertheless, the available data show nontrivial energy dependence near threshold and in the region between $E_{\rm cm}=2.1$ and $2.2$ GeV, where several nucleon resonances may contribute. A quantitative description of these data requires a simultaneous treatment of $s$-, $u$-, and $t$-channel mechanisms, together with phenomenological hadronic form factors and the proper high-energy behavior of the exchange amplitudes.

Recent coupled-channel studies of vector-meson-baryon interactions have suggested that some negative-parity nucleon resonances can couple significantly to the $\phi N$ channel~\cite{Khemchandani:2013nma}, which was reinforced in Ref.~\cite{Abreu:2024qqo}. In addition, a hidden-strangeness pentaquark candidate, denoted here as $P_s(2080)$, has been discussed as a possible molecular state with a strong coupling to $\phi N$~\cite{Khemchandani:2011et,Nam:2021ayk}. These observations motivate a detailed analysis of $\pi^- p\to\phi n$, in which conventional nucleon resonances, the possible $P_s$ state, and Reggeized meson exchanges are consistently included within a single effective Lagrangian framework.

In the present work, we investigate the reaction $\pi^- p\to\phi n$ using tree-level effective Lagrangians. The
calculation includes nucleon and nucleon-resonance contributions in the $s$- and $u$-channels, as well as $\rho$, $b_1$, and pion exchanges in the $t$-channel. The high-energy behavior of the $t$-channel amplitudes is described by Reggeized propagators. We compute total cross sections and differential cross sections, and compare the results with the available pion-induced data. We also examine a possible $N^*(2150)$ contribution by considering several spin-parity assignments. Since the same $\phi NN^*$ vertex can contribute to $\gamma p\to\phi p$, we further compare the resonance hypothesis with $\phi$ photoproduction results
from CLAS~\cite{Seraydaryan:2013ija,Dey:2014tfa}. This comparison provides a useful consistency check on whether the structure around $E_{\rm cm}=2.15$ GeV can be associated with an additional nucleon resonance rather than with background $t$-channel exchange alone.

This paper is organized as follows. In Sec.~\ref{sec:framework}, we present the effective Lagrangians, invariant amplitudes, form factors, and Reggeized propagators. In Sec.~\ref{sec:results}, we specify the numerical inputs and compare the calculated observables with existing data. In Sec.~\ref{sec:2150}, we examine a possible $N^*(2150)$ contribution in both $\pi^-p\to\phi n$ and $\gamma p\to\phi p$. Section~\ref{sec:summary} summarizes the main results and discusses possible future measurements.

%--------------------------------------------------
\section{Theoretical framework}
\label{sec:framework}
%--------------------------------------------------

%--------------------------------------------------
\subsection{$\pi^- p \to \phi n$}
\label{sec:II-1}
%--------------------------------------------------

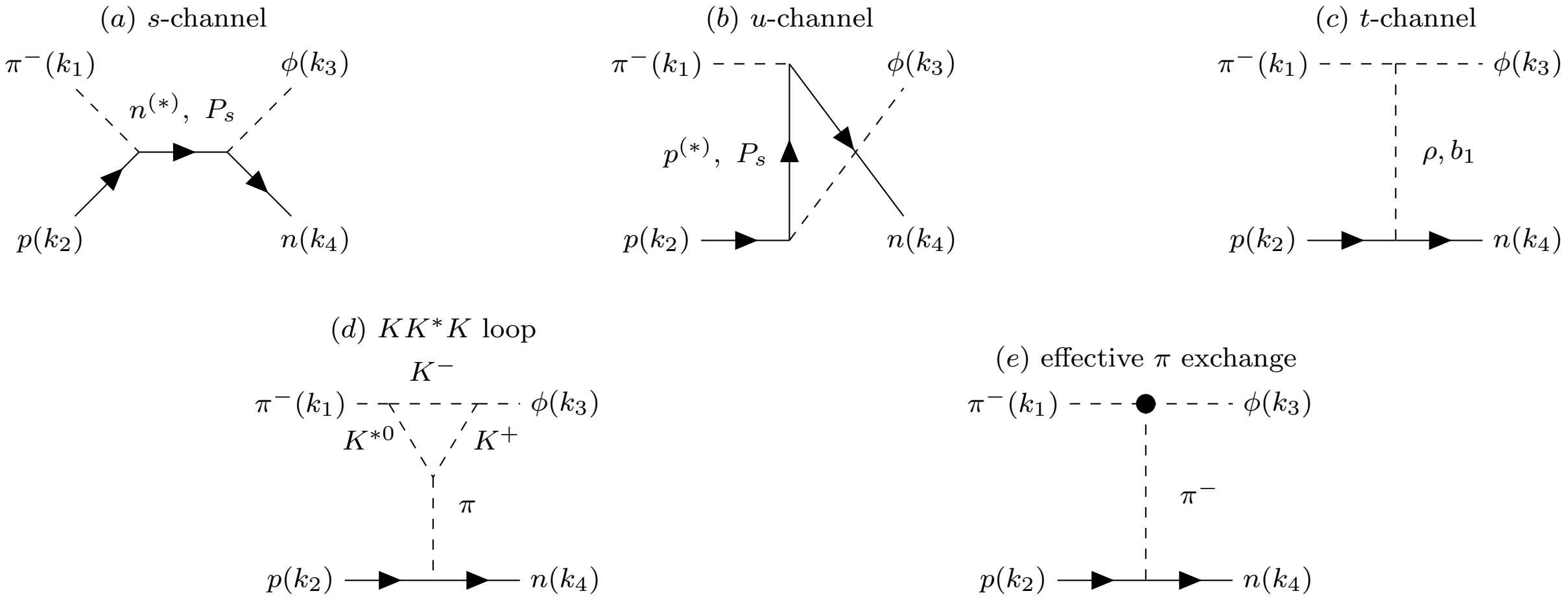
\begin{figure}[hbt!]
\centering
\footnotesize
%--------------------------------------------
\begin{subfigure}{0.31\textwidth}
\centering
\begin{tikzpicture}
\begin{feynman}
\vertex at (0, 0.9) (i1) {$\pi^-(k_1)$};
\vertex at (0,-0.9) (i2) {$p(k_2)$};
\vertex at (0.9, 0) (a);
\vertex at (1.8, 0) (b);
\vertex at (2.7, 0.9) (f1) {$\phi(k_3)$};
\vertex at (2.7,-0.9) (f2) {$n(k_4)$};
\vertex at (1.35, 0.45) () {$n^{(*)},\ P_s$};
\vertex at (1.35,1.35) () {$(a)\ s$-channel};
\diagram{
(i1) -- [scalar] (a) -- [anti fermion] (i2),
(f1) -- [scalar] (b) -- [fermion] (f2),
(a) -- [fermion] (b),
};
\end{feynman}
\end{tikzpicture}
\end{subfigure}
\hfill
%--------------------------------------------
\begin{subfigure}{0.31\textwidth}
\centering
\begin{tikzpicture}
\begin{feynman}
\vertex at (0, 0.9) (i1) {$\pi^-(k_1)$};
\vertex at (0,-0.9) (i2) {$p(k_2)$};
\vertex at (1.35, 0.9) (b);
\vertex at (1.35, -0.9) (a);
\vertex at (2.7, 0.9) (f1) {$\phi(k_3)$};
\vertex at (2.7, -0.9) (f2) {$n(k_4)$};
\vertex at (0.6, 0.0) () {$p^{(*)},\ P_s$};
\vertex at (1.35,1.35) () {$(b)\ u$-channel};
\diagram{
(i1) -- [scalar] (b) -- [fermion] (f2),
(i2) -- [fermion] (a) -- [scalar] (f1),
(a) -- [fermion] (b),
};
\end{feynman}
\end{tikzpicture}
\end{subfigure}
\hfill
%--------------------------------------------
\begin{subfigure}{0.31\textwidth}
\centering
\begin{tikzpicture}
\begin{feynman}
\vertex at (0, 0.9) (i1) {$\pi^-(k_1)$};
\vertex at (0,-0.9) (i2) {$p(k_2)$};
\vertex at (1.35, 0.9) (a);
\vertex at (1.35, -0.9) (b);
\vertex at (2.7, 0.9) (f1) {$\phi(k_3)$};
\vertex at (2.7,-0.9) (f2) {$n(k_4)$};
\vertex at (1.9, 0) () {$\rho,b_1$};
\vertex at (1.35,1.35) () {$(c)\ t$-channel};
\diagram{
(i1) -- [scalar] (a) -- [scalar] (f1),
(i2) -- [fermion] (b) -- [fermion] (f2),
(a) -- [scalar] (b),
};
\end{feynman}
\end{tikzpicture}
\end{subfigure}

\vspace{0.4cm}
%--------------------------------------------
\begin{subfigure}{0.40\textwidth}
\centering
\begin{tikzpicture}
\begin{feynman}
\vertex at (0, 0.9) (i1) {$\pi^-(k_1)$};
\vertex at (0,-0.9) (i2) {$p(k_2)$};
\vertex at (2.7, 0.9) (f1) {$\phi(k_3)$};
\vertex at (2.7, -0.9) (f2) {$n(k_4)$};
\vertex at (0.9, 0.9) (L);
\vertex at (1.8, 0.9) (R);
\vertex at (1.35, 0.15) (C);
\vertex at (1.35,-0.9) (B);
\vertex at (1.35, 1.25) () {$K^-$};
\vertex at (0.7, 0.55) () {$K^{*0}$};
\vertex at (2.0, 0.55) () {$K^+$};
\vertex at (1.7,-0.15) () {$\pi$};
\vertex at (1.35,1.65) () {$(d)\ K K^*K$ loop};
\diagram{
  (i1) -- [scalar] (L) -- [scalar] (R) -- [scalar] (f1),
  (i2) -- [fermion] (B) -- [fermion] (f2),
  (L) -- [scalar] (C),
  (R) -- [scalar] (C),
  (C) -- [scalar] (B),
};
\end{feynman}
\end{tikzpicture}
\end{subfigure}
%--------------------------------------------
%--------------------------------------------
\begin{subfigure}{0.40\textwidth}
\centering
\begin{tikzpicture}
\begin{feynman}
\vertex at (0, 0.9) (i1) {$\pi^-(k_1)$};
\vertex at (0,-0.9) (i2) {$p(k_2)$};
\vertex at (1.35, 0.9) (a);
\vertex [circle, fill, inner sep=2pt] (v) at (1.35, 0.9) {};
\vertex at (1.35, -0.9) (b);
\vertex at (2.7, 0.9) (f1) {$\phi(k_3)$};
\vertex at (2.7, -0.9) (f2) {$n(k_4)$};
\vertex at (1.9, 0) () {$\pi^-$};
\vertex at (1.35,1.35) () {$(e)$ effective $\pi$ exchange};
\diagram{
(i1) -- [scalar] (a) -- [scalar] (f1),
(i2) -- [fermion] (b) -- [fermion] (f2),
(a) -- [scalar] (b),
};
\end{feynman}
\end{tikzpicture}
\end{subfigure}
\caption{Reaction mechanisms contributing to $\pi^-p\to\phi n$. Panels (a), (b), and (c) denote the direct $s$-, $u$-, and $t$-channel contributions, respectively. The intermediate baryon states include the nucleon, nucleon resonances, and the possible $P_s(2080)$ state, while the direct $t$-channel exchanges include $\rho$ and $b_1$ mesons. Panel (d) shows the microscopic $K K^*K$ loop mechanism, which is represented phenomenologically by the effective pion exchange in panel (e).}
\label{FIG:feynman}
\end{figure}

In this subsection, we present the effective Lagrangian framework used to analyze the reaction
\begin{equation}
\pi^-(k_1)+p(k_2)\to \phi(k_3,\epsilon)+n(k_4),
\end{equation}
where $k_i$ denote the four-momenta of the external particles and $\epsilon^\mu$ is the polarization vector of the outgoing $\phi$ meson; its complex conjugate $\epsilon^{*\mu}$ appears in the production amplitudes. The reaction mechanisms considered in this work are summarized in Fig.~\ref{FIG:feynman}. Panels (a)--(c) show the direct $s$-, $u$-, and $t$-channel topologies, while panels (d) and (e) display how the microscopic $K K^*K$ loop contribution is represented by an effective pion-exchange amplitude. In the $s$- and $u$-channels, we include the nucleon pole terms, selected nucleon resonances, and the possible hidden-strangeness state $P_s(2080)$. In the $t$-channel, we consider $\rho$, $b_1$, and effective pion exchanges. We note that the effective pion exchange is not an independent elementary mechanism, since the direct $\phi\pi\pi$ coupling is suppressed by $G$ parity, but a phenomenological parametrization of the loop-induced transition.

%FIGURE--------------------------------------------
%FIGURE--------------------------------------------

The interaction Lagrangians employed in the present calculation are given by~\cite{Nam:2004,Nam:2006,SHKim:2025,Nam:2021ayk,Oh:2002,Divotgey:2013,SHKim:2016}
\begin{eqnarray}
\label{eqIV:LAG}
\mathcal{L}_{PNN}
&=&
ig_{PNN}\bar{N}P\Gamma^\pm N+\mathrm{H.c.},
\cr
\mathcal{L}_{VNN}^{(B)}
&=&
g_{VNN}\bar{N}\Gamma^\pm\gamma_5 V_{\mu}\gamma^{\mu}N+\mathrm{H.c.},
\cr
\mathcal{L}_{PNN'}
&=&
\frac{g_{PNN'}}{M_{N'}}
\bar{N}(\partial_{\mu}P)\Gamma^\pm\gamma_5 N'^{\mu}
+\mathrm{H.c.},
\cr
\mathcal{L}_{VNN'}
&=&
\frac{ig_{VNN'}}{M_{N'}}
\bar{N}\Gamma^\pm V_{\mu\nu}\gamma^{\nu}N'^\mu
+\mathrm{H.c.},
\cr
\mathcal L_{\pi NN^*}^{3/2^\pm}
&=&
\frac{g_{\pi NN^*}}{M_\pi}
\bar N \Gamma^{(\mp)}
\bm{\tau}\cdot
\partial_\mu\bm{\pi}
N^{*\mu}
+\mathrm{H.c.},
\cr
\mathcal{L}_{\phi NN^*}^{3/2^\pm}
&=&
\biggl[
- \frac{ig_1}{2M_N} \bar{N} \Gamma_\nu^{(\pm)}
- \frac{g_2}{(2M_N)^2} \partial_\nu \bar{N}\Gamma^{(\pm)}+ \frac{g_3}{(2M_N)^2} \bar{N}\Gamma^{(\pm)}\partial_\nu
\biggr]
\phi^{\mu\nu}N^*_\mu+\mathrm{H.c.},
\cr
\mathcal L_{\pi NN^*}^{7/2^\pm}
&=&
- \frac{g_{\pi NN^*}}{M_\pi^3}
\bar N \Gamma^{(\mp)}
\bm{\tau}\cdot
\partial_\mu\partial_\nu\partial_\alpha\bm{\pi}
N^{*\mu\nu\alpha}
+\mathrm{H.c.},
\cr
\mathcal{L}_{\phi NN^*}^{7/2^\pm}
&=&
\biggl[
\frac{ig_1}{(2M_N)^3}\bar{N}\Gamma_\nu^{(\pm)}
+ \frac{g_2}{(2M_N)^4}\partial_\nu\bar{N}\Gamma^{(\pm)}- \frac{g_3}{(2M_N)^4}\bar{N}\Gamma^{(\pm)}\partial_\nu
\biggr] \partial^{\alpha}\partial^{\beta}\phi^{\mu\nu} N^*_{\mu\alpha\beta} 
+\mathrm{H.c.},
\cr
\mathcal{L}_{VBB}
&=&
g_{VBB}\bar B\gamma^{\mu}V_{\mu}^{\dagger}B
+\mathrm{H.c.},
\cr
\mathcal{L}_{VVP}
&=&
\frac{ig_{VVP}}{M_P}
\epsilon^{\mu\nu\sigma\rho}
V_{\mu\nu} V_{\sigma\rho} P
+\mathrm{H.c.},
\cr
\mathcal{L}_{ABB}
&=&
\frac{ig_{ABB}}{2M_B} \bar B \sigma^{\mu\nu} \gamma_5\bm{\tau} \cdot
(\partial_\nu \mathcal{\bm{A}}_{\mu})B,
\cr
\mathcal{L}_{AVP}
&=&
g_{AVP}\, \mathcal{A}^+_{\mu}V^\mu P^-+\mathrm{H.c.},
\cr
\mathcal{L}_{VPP}
&=&
-ig_{VPP}V^\mu
\left[
P^\dagger(\partial_\mu P)
-(\partial_\mu P^\dagger)P
\right],
\cr
\mathcal{L}_{\pi NN}
&=&-ig_{\pi NN}\bar N \gamma_5\bm{\tau}\cdot\bm{\pi} N.
\end{eqnarray}
Here $P$, $V$, and $\mathcal{A}$ denote pseudoscalar, vector, and axial-vector ($b_1$) meson fields, respectively. The baryon fields $N$, $N'$, and $N^*$ represent spin-$1/2$, spin-$3/2$, and higher-spin baryons, depending on the vertex under consideration. The vector-meson field-strength tensors are defined as
\begin{equation}
V_{\mu\nu} = \partial_\mu V_\nu-\partial_\nu V_\mu,
\qquad
\phi_{\mu\nu}=\partial_\mu\phi_\nu-\partial_\nu\phi_\mu,
\end{equation}
and the Dirac tensor is defined as 
\begin{equation}
\sigma^{\mu\nu}=\frac{i}{2}[\gamma^\mu,\gamma^\nu].
\end{equation}
The parity matrices are taken as
\begin{equation}
\Gamma^{(\pm)}=(\gamma_5,\,\bold 1),
\qquad
\Gamma^{(\pm)}_\mu=(\gamma_\mu\gamma_5,\gamma_\mu),
\label{eqIV:GM}
\end{equation}
for positive- and negative-parity baryons, respectively. The corresponding operators $\Gamma^{(\pm)}$ and $\Gamma_\mu^{(\pm)}$ follow the same parity convention in the higher-spin vertices. Spin-$3/2$ and spin-$7/2$ baryons are described using the Rarita-Schwinger formalism~\cite{Rarita:1941mf}. In the present tree-level calculation, off-shell parameters in the higher-spin vertices are not introduced, since their effects can be effectively absorbed into the phenomenological couplings and cutoff parameters. Using Eq.~\eqref{eqIV:LAG}, the invariant amplitudes for the individual channels are obtained as
\begin{eqnarray}
\label{eqIV:AMP}
\mathcal{M}_{s}^{1/2\pm}
&=&
\pm I_{N^{(*)}}g_{VNB}g_{PNB}
\bar{u}(k_4)\Gamma^{\pm}\gamma_5\rlap{/}{\epsilon}^*
\frac{\rlap{/}{q}_s+M_s}
{s-M_s^2+i\Gamma_sM_s}
\Gamma^{\pm}u(k_2),
\cr
\mathcal{M}_{u}^{1/2\pm}
&=&
\pm I_{N^{(*)}}g_{VNB}g_{PNB}
\bar{u}(k_4)\Gamma^{\pm}
\frac{\rlap{/}{q}_u+M_u}
{u-M_u^2+i\Gamma_uM_u}
\rlap{/}{\epsilon}^*\gamma_5\Gamma^{\pm}u(k_2),
\cr
\mathcal{M}_{s,P_s}^{3/2^-}
&=&
+ I_{P_s} \frac{i g_{VNB}g_{PNB}}{M_{P_s}^2}
\bar{u}(k_4)
\frac{\rlap{/}{q}_s+M_s}
{s-M_s^2+i\Gamma_sM_s}
\left(k_{3\mu}\rlap{/}{\epsilon}^*
-\rlap{/}{k}_3\epsilon^*_\mu\right)
\Delta^\mu_{\ \alpha}(N^*,q_s)
 k_1^\alpha \gamma_5u(k_2),
\cr
\mathcal{M}_{u,P_s}^{3/2^-}
&=&
+I_{P_s} \frac{i g_{VNB}g_{PNB}}{M_{P_s}^2}
\bar{u}(k_4)\gamma_5 k_1^\alpha
\frac{\rlap{/}{q}_u+M_u}
{u-M_u^2+i\Gamma_uM_u}
\Delta_{\alpha}^{\ \mu}(N^*,q_u)
\left(k_{3\mu}\rlap{/}{\epsilon}^*
-\rlap{/}{k}_3\epsilon^*_\mu\right)u(k_2),
\cr
\mathcal{M}_{s,N^*}^{3/2^\pm}
&=&
\mp I_{N^*}
\frac{ig_{\phi NN^*}}{2M_N}
\frac{g_{\pi NN^*}}{M_\pi}
\bar u(k_4)\Gamma_\lambda^{(\pm)}
\left(k_3^\mu\epsilon^{*\lambda}
-k_3^\lambda\epsilon^{*\mu}\right)
\frac{\rlap{/}{q}_s+M_{N^*}}
{s-M_{N^*}^2+iM_{N^*}\Gamma_{N^*}}
\Delta_\mu^{\ \alpha}(N^*,q_s)
\Gamma^{(\mp)}k_{1\alpha}u(k_2),
\cr
\mathcal{M}_{s,N^*}^{7/2^\pm}
&=&
\mp I_{N^*}
\frac{ig_{\phi NN^*}}{(2M_N)^3}
\frac{g_{\pi NN^*}}{M_\pi^3}
\bar u(k_4)\Gamma_\lambda^{(\pm)}
k_3^\nu k_3^\delta
\left(k_3^\mu\epsilon^{*\lambda}
-k_3^\lambda\epsilon^{*\mu}\right)
\frac{\rlap{/}{q}_s+M_{N^*}}
{s-M_{N^*}^2+iM_{N^*}\Gamma_{N^*}}
\Delta_{\mu\nu\delta}^{\ \ \ \ \alpha\beta\rho}(N^*,q_s)
\cr
&&\times\Gamma^{(\mp)}
k_{1\alpha}k_{1\beta}k_{1\rho}
u(k_2),
\cr
\mathcal{M}_{t}^{V}
&=&
-I_{\rho}\times 4i g_{VBB}\frac{g_{VVP}}{M_P}
\bar{u}(k_4)\gamma^\alpha
\epsilon^{\mu\nu\sigma\rho}
q_{t\mu}
\frac{g_{\alpha\nu}-q_{t\alpha}q_{t\nu}/M_t^2}
{t-M_t^2}
k_{3\rho}\epsilon^*_\sigma u(k_2),
\cr
\mathcal{M}_{t}^{A}
&=&
I_{b_1}\times \frac{ig_{ABB}g_{AVP}}{\sqrt 2 M_N}
\bar u(k_4)
\gamma_5
\epsilon^{*\alpha}\sigma^{\mu\nu} q_{t\nu}\frac{g_{\alpha\mu}-q_{t\alpha}q_{t\mu}/M_t^2}{t-M_t^2}
u(k_2),
\cr
\mathcal{M}_{t}^{P}
&=&
-I_{\pi}\times \sqrt{2}i g_{PNN}g_{\phi\pi\pi}\, \bar u(k_4)\gamma_5 \frac{\epsilon^*\cdot k_1+\epsilon^*\cdot q_t}{t-M_t^2}u(k_2).
\end{eqnarray}
Here
\begin{equation}
q_s=k_1+k_2,\qquad
q_u=k_2-k_3,\qquad
q_t=k_1-k_3,
\end{equation}
and the Mandelstam variables are defined by
\begin{equation}
s=q_s^2,\qquad u=q_u^2,\qquad t=q_t^2.
\end{equation}
The factors $I_h$ ($h=N^{(*)},P_s,\rho,b_1,\pi$) denote the relevant isospin coefficients. For the higher-spin $\phi NN^*$ vertices, only the leading coupling term is retained in the numerical calculation, i.e., only the $g_1$ term of the $\phi NN^*$ Lagrangians in Eq.~\eqref{eqIV:LAG} is kept, with $g_1\equiv g_{\phi NN^*}$. The total invariant amplitude is written as
\begin{equation}
\mathcal{M}=\mathcal{M}_{1/2^-}+\sum_{X}\xi_X\,\mathcal{M}_X ,
\qquad
X=N,\ N^*(2120),\ N^*(2190),\ P_s,\ \pi,\ \rho,
\label{eq:xi}
\end{equation}
where $\mathcal{M}_{1/2^-}$ is the sum of the $s$- and $u$-channel amplitudes of the $N^*(1535)$, $N^*(1650)$, and $N^*(1895)$, $\mathcal{M}_X$ collects the amplitudes of the group $X$ (the $b_1$ exchange is grouped with the $\rho$), and $\xi_X=\pm1$. Two remarks on the relative phases are in order. First, the couplings of the $1/2^-$ states are complex residues of the coupled-channel $T$ matrix~\cite{Khemchandani:2013nma}, which already contain the phase of the pseudoscalar-baryon to vector-baryon transition, whereas the other amplitudes follow from the tree-level Feynman rules with real couplings and carry a common factor $i$ relative to them. This factor is explicit in Eq.~\eqref{eqIV:AMP} for the higher-spin and $t$-channel terms, and it is included for the nucleon Born terms as well, $\mathcal{M}_N=i\,(\mathcal{M}_s^{1/2^+}+\mathcal{M}_u^{1/2^+})$. Second, the overall sign of each product of couplings relative to the $1/2^-$ sector is not fixed by the available information: decay widths determine magnitudes only, and the residues are defined up to phase conventions. The sign factors $\xi_X$ are therefore determined from the data in Sec.~\ref{sec:results}. The unpolarized differential cross section in the center-of-mass frame is
calculated as
\begin{equation}
\frac{d\sigma}{d\cos\theta}
=
\frac{1}{32\pi s}
\frac{|\bm{k}_3|}{|\bm{k}_1|}
\frac{1}{2}
\sum_{\rm spins,\lambda_\phi}
|\mathcal{M}|^2 ,
\label{eq:dsigdcos}
\end{equation}
where $\theta$ is the scattering angle of the outgoing $\phi$-meson. The factor $1/2$ denotes the average over the initial proton spin, and the summation is taken over the initial and final baryon spin and the $\phi$-meson polarization. The total cross section is obtained by integrating Eq.~\eqref{eq:dsigdcos} over $\cos\theta$. The spin-$3/2$ and spin-$7/2$ projection operators used in the baryon propagators are
\begin{eqnarray}
\label{eqIV:DELTA}
& &\Delta_{\alpha_1}^{\beta_1}(N^*,q_s)
= -g_{\alpha_1}^{\beta_1}
+\frac13\gamma_{\alpha_1}\gamma^{\beta_1}
+\frac{\rlap{/}{p}}{3p^2}
\left(
\gamma_{\alpha_1}p^{\beta_1}
-p_{\alpha_1}\gamma^{\beta_1}
\right)
+\frac{2}{3p^2}p_{\alpha_1}p^{\beta_1},
\cr
& &\Delta_{\alpha_1\alpha_2\alpha_3}^{\beta_1\beta_2\beta_3}
(N^*,q_s)
=
-\frac{1}{36}\sum_{P(\alpha),P(\beta)}
\biggl[
\bar g_{\alpha_1}^{\beta_1}
\bar g_{\alpha_2}^{\beta_2}
\bar g_{\alpha_3}^{\beta_3} -\frac37
\bar g_{\alpha_1}^{\beta_1}
\bar g_{\alpha_2\alpha_3}
\bar g^{\beta_2\beta_3}
-\frac37
\bar\gamma_{\alpha_1}\bar\gamma^{\beta_1}
\bar g_{\alpha_2}^{\beta_2}
\bar g_{\alpha_3}^{\beta_3}
+\frac{3}{35}
\bar\gamma_{\alpha_1}\bar\gamma^{\beta_1}
\bar g_{\alpha_2\alpha_3}
\bar g^{\beta_2\beta_3}
\biggr].
\end{eqnarray}
Here $p$ denotes the momentum of the intermediate baryon, i.e., $p=q_s$ ($q_u$) in the $s$- ($u$-) channel. In the spin-$7/2$ projector, the summation runs over all permutations of the Lorentz indices $\alpha_i$ and $\beta_i$, and the barred quantities are defined as $\bar g_{\mu\nu}=g_{\mu\nu}-p_\mu p_\nu/p^2$ and $\bar\gamma_\mu=\gamma_\mu-p_\mu\rlap{/}{p}/p^2$. The finite spatial extension of hadrons is taken into account by introducing phenomenological strong form factors at the interaction vertices. For each exchanged hadron $h$, we use
\begin{equation}
\label{eqIV:FF}
F_x^h\equiv F(x,M_h,\Lambda_h)
=
\frac{\Lambda_h^4}
{\Lambda_h^4+(x-M_h^2)^2},
\end{equation}
where $x=s,t,u$, $M_h$ is the mass of the exchanged hadron, and $\Lambda_h$ is the cutoff parameter. For the combined $s$- and $u$-channel spin-$1/2$ baryon contributions, we employ the common form factor
\begin{equation}
\label{eq:FC}
F_c^{N^{(*)}}(s,u)
=
1-\left[1-F_s^{N^{(*)}}(s)\right]
  \left[1-F_u^{N^{(*)}}(u)\right].
\end{equation}
This form preserves the crossing-symmetric structure of the baryon exchange amplitude and avoids introducing different suppressions for the two Born-type channels. Similar prescriptions have been used in meson photoproduction analyses~\cite{Davidson:2001rk,Nam:2005uq}. The cutoff parameters are fixed phenomenologically by comparison with the available experimental data, as discussed in Sec.~\ref{sec:results}.

At higher energies, the simple Feynman propagator for a single $t$-channel exchange is not sufficient to describe the asymptotic behavior of the amplitude. We therefore Reggeize the $t$-channel $\rho$, $b_1$, and pion exchanges by replacing the ordinary propagators with the corresponding Regge propagators. This procedure effectively involves the exchange of the full Regge trajectory for each meson~\cite{Guidal:1997}. The replacements are
\begin{eqnarray}
\label{eqIV:RG}
\frac{1}{t-M_{\rho}^2}
\Longrightarrow
\mathcal{P}^{\rho}_{\rm Regge}
&=&
\left(\frac{s}{s_0}\right)^{\alpha_\rho(t)-1}
\frac{\pi\alpha'_\rho}{\sin[\pi\alpha_\rho(t)]}
\frac{S_\rho+e^{-i\pi\alpha_\rho(t)}}{2}
\frac{1}{\Gamma[\alpha_\rho(t)]},
\cr
\frac{1}{t-M_{b_1}^2}
\Longrightarrow
\mathcal{P}^{b_1}_{\rm Regge}
&=&
\left(\frac{s}{s_0}\right)^{\alpha_{b_1}(t)-1}
\frac{\pi\alpha'_{b_1}}{\sin[\pi\alpha_{b_1}(t)]}
\frac{S_{b_1}+e^{-i\pi\alpha_{b_1}(t)}}{2}
\frac{1}{\Gamma[\alpha_{b_1}(t)]},
\cr
\frac{1}{t-M_{\pi}^2}
\Longrightarrow
\mathcal{P}^{\pi}_{\rm Regge}
&=&
\left(\frac{s}{s_0}\right)^{\alpha_{\pi}(t)}
\frac{\pi\alpha'_{\pi}}{\sin[\pi\alpha_{\pi}(t)]}
\frac{S_{\pi}+e^{-i\pi\alpha_{\pi}(t)}}{2}
\frac{1}{\Gamma[1+\alpha_{\pi}(t)]}.
\end{eqnarray}
The signature factors are chosen according to the spin and naturality of the exchanged trajectory. In particular, for the vector and axial-vector exchanges considered here, we take $S_\rho=S_{b_1}=-1$, while $S_\pi=+1$ for the pion trajectory~\cite{Guidal:1997,Guidal:1997hy}. The Regge trajectories are taken as
\begin{eqnarray}
\label{eqIV:TRAJ}
\alpha_\rho(t)&=&0.55+0.8t,
\cr
\alpha_{\pi,b_1}(t)&=&0.7(t-M_\pi^2),
\end{eqnarray}
where $t$ is given in units of GeV$^2$. The $b_1$ exchange is assumed to lie on the same trajectory as the pion, i.e., the two unnatural-parity exchanges are treated as exchange degenerate. This is supported by the fact that the pion trajectory evaluated at the $b_1$ mass gives $\alpha_\pi(M_{b_1}^2)\simeq1.04$, so that the $b_1(1235)$ is indeed located on the pion trajectory within the usual uncertainties of the Regge-trajectory parameters. Since the $b_1$ is a spin-1 exchange, its Regge propagator in Eq.~\eqref{eqIV:RG} carries the factor $(s/s_0)^{\alpha(t)-1}/\Gamma[\alpha(t)]$ appropriate to a leading spin-1 state, whereas the pion propagator carries $(s/s_0)^{\alpha(t)}/\Gamma[1+\alpha(t)]$.
The scale parameter $s_0$ controls the overall energy dependence of the Reggeized $t$-channel amplitudes and is determined by fitting the available $\pi^-p\to\phi n$ data, as described in Sec.~\ref{sec:results}.

We include the $N^*(2120,3/2^-)$ and $N^*(2190,7/2^-)$ resonances listed in the PDG~\cite{PDG:2026mpi}. Their coupling constants are determined from the experimental decay widths using the following decay-width formulas:
\begin{eqnarray}
\label{coupling:PI}
\Gamma(N^*_{3/2^\pm}\to\pi N)
&=&
\frac{g_{\pi NN^*}^2}{4\pi}
\frac{p_N^3}{M_\pi^2 M_{N^*}}
(E_N\pm M_N),
\cr
\Gamma(N^*_{7/2^\pm}\to\pi N)
&=&
\frac{6}{35}
\frac{g_{\pi NN^*}^2}{4\pi}
\frac{p_N^7}{M_\pi^6 M_{N^*}}
(E_N\pm M_N),
\end{eqnarray}
and
\begin{eqnarray}
\label{coupling:PHI}
\Gamma(N^*_{3/2^\pm}\to VN) &=&
\frac{1}{12\pi}
\frac{k_V}{M_{N^*}}(E_N\mp M_N) \left\{\bar g_{VNN^*}^2[2E_N(E_N\pm M_N)+(M_{N^*}\pm M_N)^2+2M_V^2]
\right\},
\cr
\Gamma(N^*_{7/2^\pm}\to VN) &=&
\frac{1}{210\pi}
\frac{k_V^5}{M_{N^*}}(E_N\mp M_N) \left\{\bar g_{VNN^*}^2[6E_N(E_N\pm M_N)+(M_{N^*}\pm M_N)^2+6M_V^2]
\right\},
\cr 
\bar g_{VNN^*} &=& \frac{g_{VNN^*}}{(2M_N)^{n-1}},\quad n=j+1/2,
\end{eqnarray}
where $j$ is the spin of $N^*$. The above decay-width formulas are taken from Ref.~\cite{SHKim:2025}. For the $\pi NN^*$ couplings, the coupling constants are directly determined from the experimental decay widths using these formulas. Specifically, we adopt the PDG estimates $M_{N^*}=2120$ MeV, $\Gamma_{N^*}=300$ MeV for $N^*(2120)$ and $M_{N^*}=2180$ MeV, $\Gamma_{N^*}=400$ MeV for $N^*(2190)$, together with the branching ratios $\Gamma_{\pi N}/\Gamma_{N^*}=10\%$ and $\Gamma_{\omega N}/\Gamma_{N^*}=20\%$ for $N^*(2120)$, and $\Gamma_{\pi N}/\Gamma_{N^*}=15\%$ and $\Gamma_{\omega N}/\Gamma_{N^*}=20\%$ for $N^*(2190)$. These values lie within the ranges quoted in the PDG, i.e., $5$--$15\%$ ($\pi N$) and $4$--$20\%$ ($\omega N$) for $N^*(2120)$, and $10$--$20\%$ ($\pi N$) and $8$--$20\%$ ($\omega N$) for $N^*(2190)$~\cite{PDG:2026mpi}.

For the $\phi NN^*$ couplings, however, the corresponding experimental decay widths are not available. Therefore, we first determine the $\omega NN^*$ coupling constants, $g_{\omega NN^*}$, from the experimental $N^*\to\omega N$ decay widths using the above formulas. Following Ref.~\cite{Sibirtsev:2000}, the resulting $\omega NN^*$ couplings are converted into the corresponding $\phi NN^*$ couplings using the SU(3) mixing relation
\begin{equation}
g_{\phi NN^*}\approx -\tan(\Delta\theta_V)\,g_{\omega NN^*}\approx -0.065\,g_{\omega NN^*},
\label{eq:OZI}
\end{equation}
where $\Delta\theta_V=3.7^\circ$ is the deviation of the $\omega$-$\phi$ mixing angle from ideal mixing, following Ref.~\cite{Sibirtsev:2000}.

%--------------------------------------------------
\subsection{$\gamma p \to \phi p$}
\label{sec:II-2}
%--------------------------------------------------

\begin{figure}[hbt!]
\centering
\footnotesize{
%--------------------------------------------
\begin{subfigure}{0.35\textwidth}
\begin{tikzpicture}
\begin{feynman}
\vertex at (0, 0.9) (i1) {$\pi^-$};
\vertex at (0,-0.9) (i2) {$p$};
\vertex at (0.9, 0) (a);
\vertex at (1.8, 0) (b);
\vertex at (2.7, 0.9) (f1) {$\phi$};
\vertex at (2.7,-0.9) (f2) {$n$};
\vertex at (1.35, 0.35) () {$N^*$};
\vertex at (1.35,1.35) () {$(a)$};
\diagram{
(i1) -- [scalar] (a) -- [anti fermion] (i2),
(f1) -- [scalar] (b) -- [fermion] (f2),
(a) -- [fermion] (b),
};
\end{feynman}
\end{tikzpicture}
\end{subfigure}
%--------------------------------------------
\begin{subfigure}{0.35\textwidth}
\begin{tikzpicture}
\begin{feynman}
\vertex at (0, 0.9) (i1) {$\gamma$};
\vertex at (0,-0.9) (i2) {$p$};
\vertex at (0.9, 0) (a);
\vertex at (1.8, 0) (b);
\vertex at (2.7, 0.9) (f1) {$\phi$};
\vertex at (2.7,-0.9) (f2) {$p$};
\vertex at (1.35, 0.35) () {$N^*$};
\vertex at (1.35,1.35) () {$(b)$};
\diagram{
(i1) -- [photon] (a) -- [anti fermion] (i2),
(f1) -- [scalar] (b) -- [fermion] (f2),
(a) -- [fermion] (b),
};
\end{feynman}
\end{tikzpicture}
\end{subfigure}
}
\caption{Schematic comparison of the $s$-channel mechanisms in (a) $\pi^-p\to\phi n$ and (b) $\gamma p\to\phi p$. The two processes share the same $\phi NN^*$ vertex, which allows the resonance contribution inferred from pion-induced production to be tested in photoproduction.}
\label{FIGIV:GAMMA}
\end{figure}
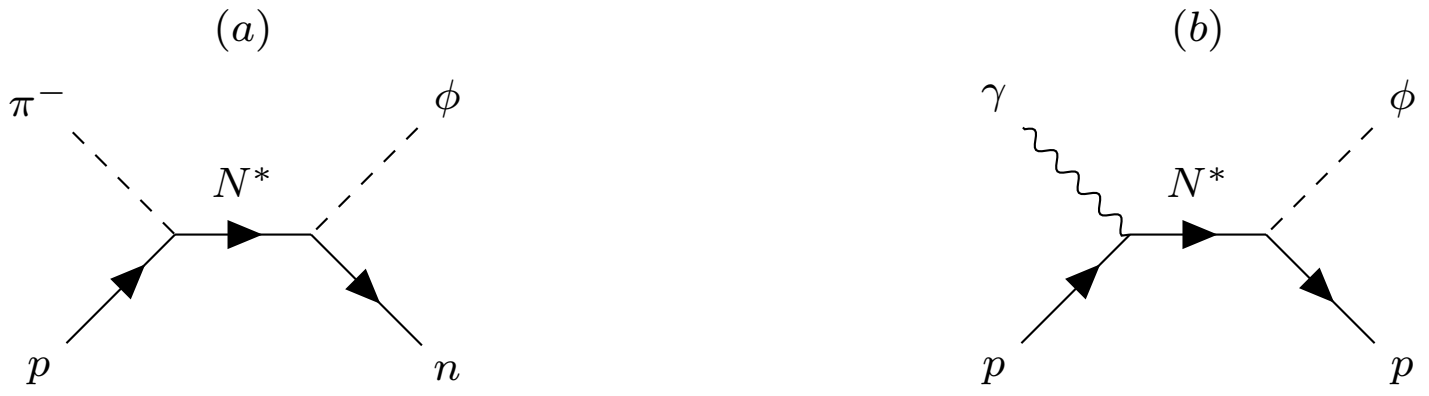

To further examine the resonance contributions, we also consider $\phi$-meson photoproduction. Figure~\ref{FIGIV:GAMMA} illustrates the connection between the $s$-channel mechanism in $\pi^-p\to\phi n$ and that in $\gamma p\to\phi p$. Since the two reactions share the same final $\phi NN^*$ vertex, the resonance contributions considered in the pion-induced reaction can also be tested against the photoproduction data.

%FIGURE--------------------------------------------
%FIGURE--------------------------------------------

The photoproduction process was previously investigated in Refs.~\cite{Kim:2019kef,Kim:2021adl}, where the background contributions from Pomeron, meson, and nucleon exchanges were included. In the present work, we extend the previous model by incorporating the subthreshold $N^*(1535)$, $N^*(1650)$, and $N^*(1895)$ resonances, as well as the $N^*(2120)$ and $N^*(2190)$ resonances, as done in Sec.~\ref{sec:II-1}. The interaction Lagrangians for the $\phi NN^*$ vertices are given in Eq.~(\ref{eqIV:LAG}). Those for the $\gamma NN^*$ vertices are expressed as follows:
\begin{eqnarray}
\label{eqIV:LAG2}
\mathcal{L}_{\gamma N N^*}^{1/2\pm} &=&
\frac{eh_1}{2M_N} \bar{N} \Gamma^{(\mp)} \sigma_{\mu\nu} \partial^\nu A^\mu N^*
+ \mbox{H.c.},
\cr
\mathcal{L}_{\gamma N N^*}^{3/2\pm} &=&
\left[
- \frac{ieh_1}{2M_N} \bar{N} \Gamma_\nu^{(\pm)}
- \frac{eh_2}{(2M_N)^2} \partial_\nu \bar{N} \Gamma^{(\pm)}
\right] F^{\mu\nu} N^*_\mu + \mbox{H.c.},
\cr
\mathcal{L}_{\gamma N N^*}^{7/2\pm} &=&
\left[
\frac{ieh_1}{(2M_N)^3} \bar{N} \Gamma_\nu^{(\pm)}
+ \frac{eh_2}{(2M_N)^4} \partial_\nu \bar{N} \Gamma^{(\pm)}
\right] \partial^{\alpha} \partial^{\beta} F^{\mu\nu} N^*_{\mu\alpha\beta}
+ \mbox{H.c.},
\end{eqnarray}
where $e$ denotes the electric charge, $A^\mu$ is the photon field, and $F^{\mu\nu} =\partial^\mu A^\nu - \partial^\nu A^\mu$ is the electromagnetic (EM) field-strength tensor. The EM transition coupling constants $h_1$ and $h_2$ are determined from the helicity
amplitudes $A_{1/2}$ and $A_{3/2}$ given in the PDG~\cite{PDG:2026mpi,Sarantsev:2025lik} and are summarized in Table~\ref{TAB1}.
Further details can be found in Ref.~\cite{SHKim:2025}.
%TABLE>>>
\begin{table*}[h]
\centering
\setlength{\tabcolsep}{1.5em}
\begin{tabular}{ccc}
\hline\hline
Baryons & $A_{1/2}$ & $A_{3/2}$   \\
\hline
$N^*(1535)$ &  0.102 & $-$   \\
$N^*(1650)$ &  0.031 & $-$   \\
$N^*(1895)$ & -0.021 & $-$   \\
$N^*(2120)$ &  0.026 & 0.047 \\
$N^*(2190)$ & -0.060 & 0.051 \\
\hline\hline
\end{tabular}
\caption{The helicity amplitudes $A_{1/2}$ and $A_{3/2}$ of the nucleon resonances, expressed in units of $\mathrm{GeV}^{-1/2}$~\cite{PDG:2026mpi,Sarantsev:2025lik}.}
\label{TAB1}
\end{table*}
%TABLE<<<

%-------------------------------------------------
\section{Numerical results}
\label{sec:results}
%-------------------------------------------------
In this section, we present the numerical results for the $\pi^-p\to\phi n$ reaction and compare them with the available experimental data. The calculation combines baryon-exchange mechanisms in the $s$- and $u$-channels with Reggeized meson-exchange mechanisms in the $t$-channel. The baseline baryonic sector contains the nucleon, the $s$-wave states $N^*(1535)$, $N^*(1650)$, and $N^*(1895)$ motivated by the vector-meson-baryon coupled-channel analysis of Ref.~\cite{Khemchandani:2013nma}, and the possible hidden-strangeness pentaquark state $P_s(2080,3/2^-)$ discussed as a $K^*\Sigma$ molecular configuration~\cite{Khemchandani:2011et,Nam:2021ayk}. In addition to these contributions, the $N^*(2120)$ and $N^*(2190)$ resonances listed in the PDG are also included in the calculation. The $t$-channel part consists of $\rho$, $b_1$, and effective pion exchanges, with the latter parametrizing the loop mechanism shown in Figs.~\ref{FIG:feynman}(d,e).

All numerical inputs used in the calculation are collected in Table~\ref{TABII:PARAMS}: the first block lists the baseline baryon-exchange parameters, the second block lists the additional established $N^*$ states, and the third block lists the Reggeized $t$-channel exchanges. For baryon exchanges, $g_1$ and $g_2$ denote the $\pi NN^{(*)}$ and $\phi NN^{(*)}$ couplings, respectively. For the $t$-channel exchanges, they denote $g_{\phi\pi h}$ and $g_{NNh}$. The resonance masses and widths are taken from Refs.~\cite{PDG:2026mpi,Khemchandani:2013nma,Khemchandani:2011et,Agatao:2025}, the $t$-channel couplings from Refs.~\cite{Gao:2000,Wang:2024,Divotgey:2013,Oh:2002,Machleidt:1987}, and the remaining cutoff and scale parameters are fixed phenomenologically. We emphasize that the coupling $g_{\phi\pi\pi}=0.05$ of the effective pion exchange is not the on-shell $\phi\pi\pi$ coupling: the latter, extracted from the measured branching ratio $\mathcal{B}(\phi\to\pi^+\pi^-)\simeq7\times10^{-5}$~\cite{PDG:2026mpi} with the $VPP$ Lagrangian of Eq.~\eqref{eqIV:LAG}, is $g_{\phi\pi\pi}^{\rm on\text{-}shell}\simeq7\times10^{-3}$ and is dominated by $\rho$-$\omega$-$\phi$ mixing. In the present reaction the exchanged pion is far off shell, and $g_{\phi\pi\pi}$ should be understood as an effective parameter that absorbs the $KK^*K$ loop transition of Fig.~\ref{FIG:feynman}(d) together with its off-shell momentum dependence. Its value is fixed by the forward differential cross section at the highest energies, where this mechanism dominates; the near-threshold total cross section is insensitive to it.
Note that the EM transition coupling constants $h_1$ and $h_2$ [see Eq.~(\ref{eqIV:LAG2})] are involved only for the photoproduction process.
%TABLE>>>
\begin{table*}[b]
\centering
\scriptsize
\renewcommand{\arraystretch}{1.18}
\begin{tabular}{cccccccc}
\hline
\hline
Sector
& State or exchange
& $J^P$
& $M-i\Gamma/2$ [MeV]
& $g_1$
& $g_2$
& $s_0$ [GeV$^2$], $\Lambda_h$ [MeV]
& $(h_1,h_2)$   \\
\hline
\multirow{7}{*}{Baseline baryon}
& $N$ & $1/2^+$ & $938-i0$ & $13.3$ & $-1.47$ & $\cdots,\ 620$ &   \\
& $N^*(1535)$ & $1/2^-$ & $1504-i55$ & $0.9-i0.3$ & $1.4+i2.2$ & $\cdots,\ 620$ & (0.714, $\cdots$)   \\
& \multirow{2}{*}{$N^*(1650)$} & \multirow{2}{*}{$1/2^-$} & $1668-i28$ & $-0.5-i0.5$ & $4.1-i2.7$ & $\cdots,\ 620$ & (0.194, $\cdots$)   \\
& & & $1673-i67$ & $1.3-i0.6$ & $4.5+i5.2$ & $\cdots,\ 620$ &   \\
& \multirow{2}{*}{$N^*(1895)$} & \multirow{2}{*}{$1/2^-$} & $1801-i96$ & $0.5+i0.3$ & $2.1+i1.8$ & $\cdots,\ 620$ & (-0.108, $\cdots$)   \\
& & & $1912-i54$ & $0.1-i0.5$ & $0.9-i0.2$ & $\cdots,\ 620$ &   \\
& $P_s(2080)$ & $3/2^-$ & $2071-i49.5$ & $0.369$ & $0.285+i0.01$ & $\cdots,\ 1000$ &   \\
\hline
\multirow{2}{*}{Additional baryon}
& $N^*(2120)$ & $3/2^-$ & $2120-i150$ & $0.282$ & $-0.136$ & $\cdots,\ 620$ & (0.223, 0.338)   \\
& $N^*(2190)$ & $7/2^-$ & $2180-i200$ & $0.0222$ & $-3.42$ & $\cdots,\ 620$ & (13.8, -12.8)   \\
\hline
\multirow{3}{*}{$t$ channel}
& $\rho(770)$ & $1^-$ & $763-i73$ & $0.0243$ & $3.363$ & $1,\ 1000$ &   \\
& $b_1(1235)$ & $1^+$ & $1229.5-i71$ & $2.0\ {\rm MeV}$ & $8.83$ & $1,\ 1000$ &   \\
& $\pi^-(140)$ & $0^-$ & $139.57-i1.3\times10^{-14}$ & $0.05$ & $13.3$ & $1,\ 1000$ &    \\
\hline
\hline
\end{tabular}
\caption{Unified list of input parameters used in the numerical calculation. For baryon exchanges, $g_1=g_{\pi NN^{(*)}}$ and $g_2=g_{\phi NN^{(*)}}$; for $t$-channel exchanges, $g_1=g_{\phi\pi h}$ and $g_2=g_{NNh}$. The last column gives $s_0$ and $\Lambda_h$ when both are used; for baryon exchanges, only the cutoff $\Lambda_h$ is relevant. The EM transition coupling constants $h_1$ and $h_2$ are involved only for the photoproduction process. The cutoff parameters for the $N^*$ contribution for the photoproduction process are fixed to be $\Lambda_{N^*} = 530\ {\rm MeV}$.}
\label{TABII:PARAMS}
\end{table*}
%TABLE<<<

%FIGURE
\begin{figure}[hbt!]
\centering
\begin{tabular}{cc}
\topinset{(a)}{\includegraphics[width=5.5cm]{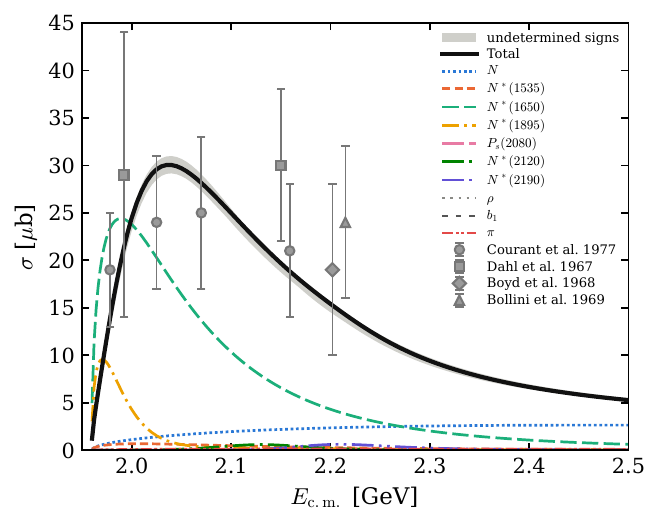}}{-0.4cm}{0.3cm}
\topinset{(b)}{\includegraphics[width=5.5cm]{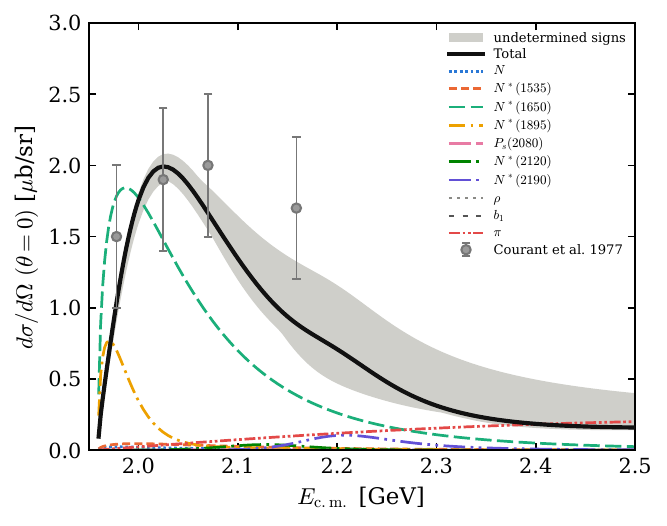}}{-0.4cm}{0.3cm}
\end{tabular}
\caption{(a) Total cross section and (b) forward differential cross section $d\sigma/d\Omega$ at $\theta=0$ for the $\pi^-p\to\phi n$ reaction obtained from the baseline calculation. The individual contributions from the different reaction mechanisms are also shown. The gray bands indicate the range spanned by the sign combinations that the total cross-section data do not determine (see text). The experimental data are taken from Refs.~\cite{Courant:1977,Dahl:1967,Boyd:1968,Bollini:1969,Ayres:1974}.}
\label{FIGIV:TCS}
\end{figure}
%FIGURE
%FIGURE
\begin{figure}[hbt!]
\centering
\begin{tabular}{cccc}
\topinset{(a)}{\includegraphics[width=4.2cm]{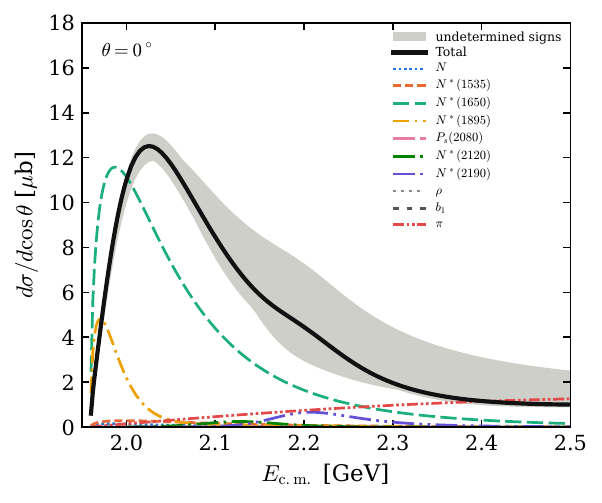}}{-0.4cm}{0.3cm}
\topinset{(b)}{\includegraphics[width=4.2cm]{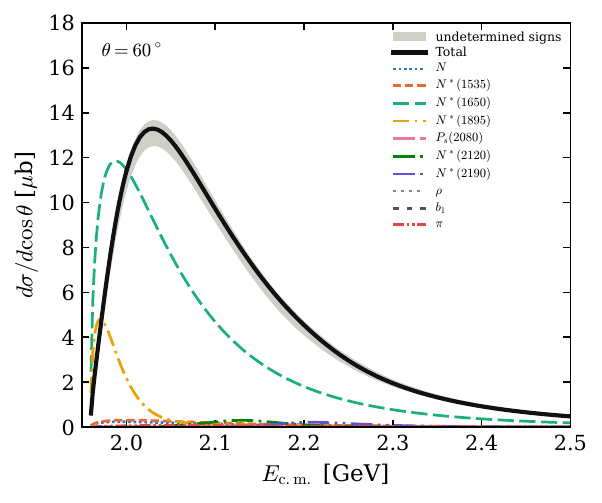}}{-0.4cm}{0.3cm}
\topinset{(c)}{\includegraphics[width=4.2cm]{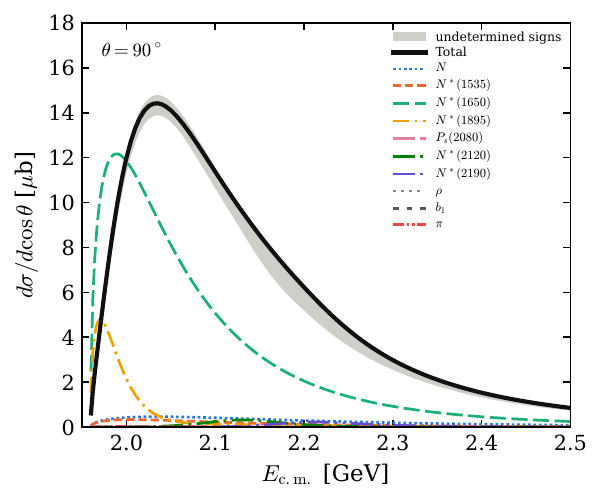}}{-0.4cm}{0.3cm}
\topinset{(d)}{\includegraphics[width=4.2cm]{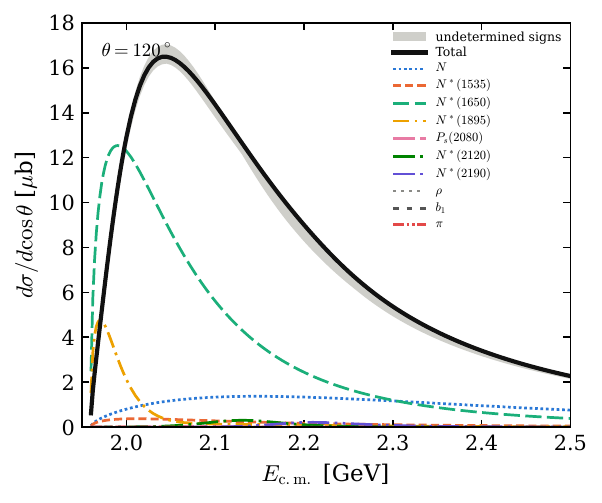}}{-0.4cm}{0.3cm}
\end{tabular}
\caption{Differential cross sections $d\sigma/d\cos\theta$ as functions of $E_{\rm cm}$ at
fixed scattering angles. Panels
(a)--(d) correspond to $\theta=0^\circ$, $60^\circ$, $90^\circ$, and $120^\circ$, respectively. The gray bands are defined as in Fig.~\ref{FIGIV:TCS}.}
\label{FIG:DCS1}
\end{figure}
\begin{figure}[hbt!]
\centering
\begin{tabular}{ccc}
\topinset{(a)}{\includegraphics[width=5cm]{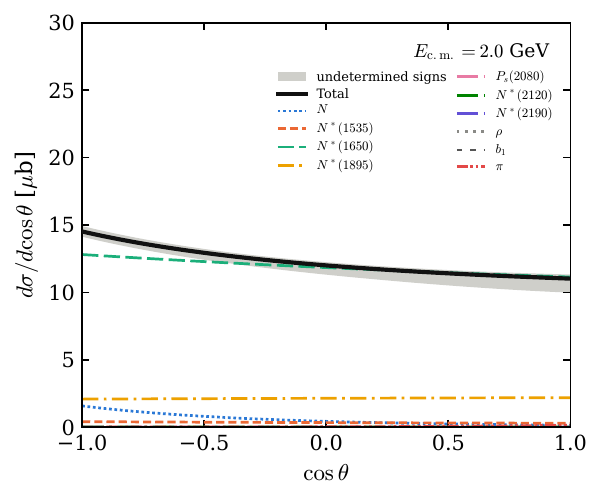}}{-0.4cm}{0.3cm}
\topinset{(b)}{\includegraphics[width=5cm]{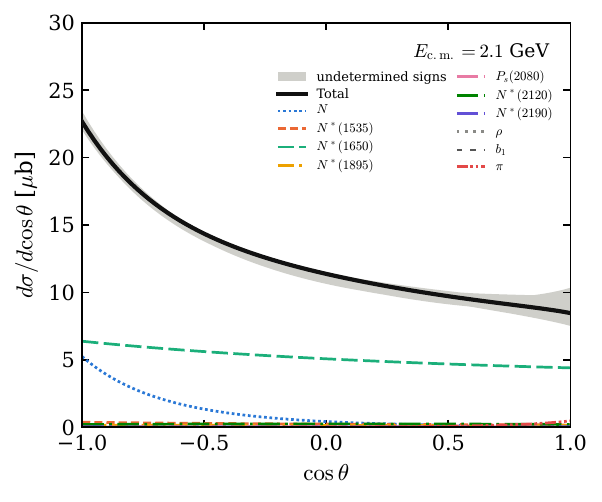}}{-0.4cm}{0.3cm}
\topinset{(c)}{\includegraphics[width=5cm]{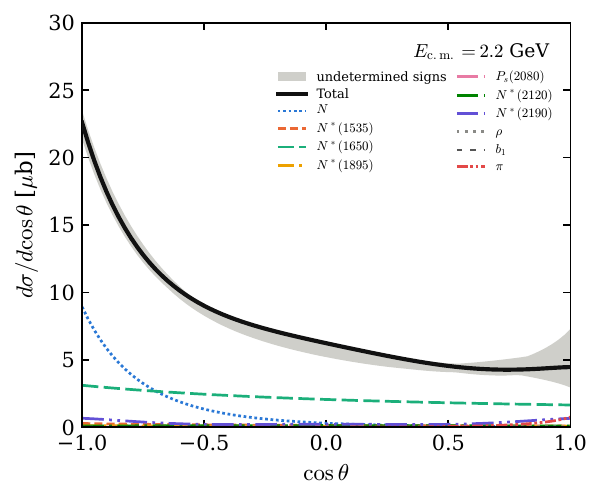}}{-0.4cm}{0.3cm}
\end{tabular}
\begin{tabular}{cc}
\topinset{(d)}{\includegraphics[width=5cm]{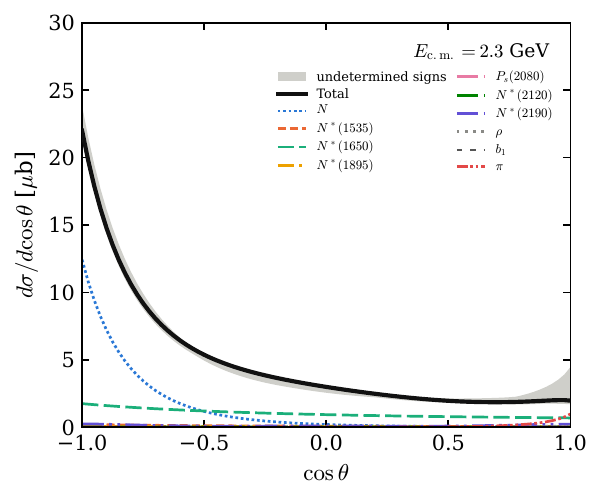}}{-0.4cm}{0.3cm}
\topinset{(e)}{\includegraphics[width=5cm]{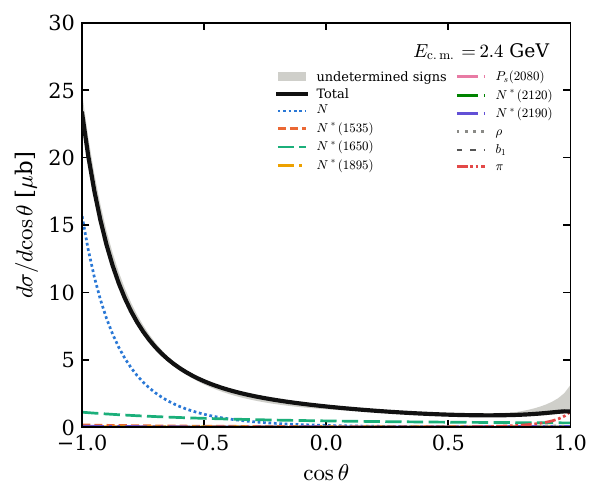}}{-0.4cm}{0.3cm}
\end{tabular}
\caption{Differential cross sections $d\sigma/d\cos\theta$ as
functions of $\cos\theta$ at fixed center-of-mass energies. Panels
(a)--(e) correspond to $E_{\rm cm}=2.0$, $2.1$, $2.2$, $2.3$,
and $2.4$ GeV, respectively. The gray bands are defined as in Fig.~\ref{FIGIV:TCS}.}
\label{FIG:DCS2}
\end{figure}

%FIGURE
We first determine the sign factors $\xi_X$ of Eq.~\eqref{eq:xi} from the eight total cross-section data points shown in Fig.~\ref{FIGIV:TCS}(a) by evaluating $\chi^2$ for all $2^6=64$ sign combinations. Only $\xi_N$ is determined by these data: the 32 combinations with $\xi_N=-1$ give $\chi^2=5.2$--$6.1$, whereas those with $\xi_N=+1$ give $\chi^2=10.3$--$12.7$. The nucleon Born terms and the $1/2^-$ states populate the same $J=1/2$ partial waves, so that their interference survives in the angle-integrated cross section. Reversing any one of the other five signs changes $\chi^2$ by less than $0.5$. We therefore take $\xi_N=-1$ and, for the remaining signs, the combination with the lowest $\chi^2$ as the nominal choice; the range spanned by the 32 combinations with $\xi_N=-1$ is shown as gray bands in Figs.~\ref{FIGIV:TCS}--\ref{FIG:DCS2}. With these signs the common cutoff $\Lambda_h=620$ MeV of the nucleon and the $N^*$ states is at the minimum of $\chi^2$ ($\chi^2=10.7$, $5.2$, and $7.3$ for $\Lambda_h=600$, $620$, and $640$ MeV).

Figure~\ref{FIGIV:TCS} shows the total cross section and the forward differential cross section for the $\pi^-p\to\phi n$ reaction. The experimental data are taken from Refs.~\cite{Courant:1977,Dahl:1967,Boyd:1968,Bollini:1969,Ayres:1974}. In Fig.~\ref{FIGIV:TCS}(a), the individual contributions are displayed together with the full result, which reaches $30\,\mu$b at $E_{\rm cm}=2.04$ GeV and describes the data with $\chi^2=5.2$ for eight points. The near-threshold enhancement is mainly driven by the subthreshold $N^*(1650)$ and $N^*(1895)$ contributions, which couple to the $\phi N$ channel through the vector-meson-baryon dynamics. Above $E_{\rm cm}\approx2.3$ GeV, the nucleon-pole contribution is the largest individual one and, together with its interference with the $1/2^-$ amplitudes, accounts for more than half of the total cross section, whereas the Reggeized $t$-channel exchanges remain small in the angle-integrated cross section.

Figure~\ref{FIGIV:TCS}(b) shows the forward differential cross section $d\sigma/d\Omega$ at $\theta=0$, where $d\sigma/d\Omega=(1/2\pi)\,d\sigma/d\cos\theta$ for the azimuthally symmetric unpolarized reaction. The threshold region is again dominated by the baryon-exchange contributions, while the forward-angle behavior at higher energies is increasingly governed by the effective pion exchange; the $\rho$ and $b_1$ exchanges give only minor contributions. Because the sign of the effective pion exchange is not determined by the total cross section, the forward cross section above $E_{\rm cm}\approx2.1$ GeV carries a sizable uncertainty, as shown by the band.

The energy dependence of the angular distributions is shown in Fig.~\ref{FIG:DCS1} for four fixed scattering angles,
$\theta=0^\circ$, $60^\circ$, $90^\circ$, and $120^\circ$. At $\theta=60^\circ$, $90^\circ$, and $120^\circ$ the results depend only weakly on the undetermined signs, whereas at $\theta=0^\circ$ the interference of the effective pion exchange with the baryon amplitudes makes the result above $E_{\rm cm}\approx2.1$ GeV sensitive to them; e.g., $d\sigma/d\cos\theta=1.2\,\mu$b at $E_{\rm cm}=2.4$ GeV for the nominal signs, with a range of $1.0$--$3.1\,\mu$b. In the resonance region $E_{\rm cm}\approx2.0$--$2.2$ GeV, the cross section at $\theta=120^\circ$ is larger than the forward one, and at backward angles the nucleon-exchange contribution becomes relatively more visible. The calculated results therefore reflect the expected interplay between the $t$-channel background and the $s$- and $u$-channel baryon contributions.

%FIGURE
%FIGURE

Figure~\ref{FIG:DCS2} displays the angular dependence of $d\sigma/d\cos\theta$ at fixed center-of-mass energies
$E_{\rm cm}=2.0$, $2.1$, $2.2$, $2.3$, and $2.4$ GeV. Near threshold, the distribution is relatively flat, reflecting the dominance of the $s$-channel resonance contributions. With increasing energy, the distribution develops a pronounced backward peak, which originates from the $u$-channel nucleon exchange and its interference with the $1/2^-$ amplitudes and is independent of the undetermined signs, together with a forward rise from the Reggeized effective pion exchange, whose size depends on them. This behavior suggests that precise angular-distribution data in the near-threshold region would be particularly useful for isolating the resonance contributions. 

%-------------------------------------------------
\section{Possible $N^*(2150)$ Contribution}
\label{sec:2150}
%-------------------------------------------------
Within the large experimental uncertainties, the data for the total cross section may exhibit a structure in the region between $E_{\rm cm}=2.1$ and $2.2$ GeV. With the signs determined in Sec.~\ref{sec:results}, the calculation including the established $N^*(2120)$ and $N^*(2190)$ resonances already describes the eight data points with $\chi^2=5.2$. To quantify how much room the data leave for a further state, we introduce an additional hypothetical $N^*(2150)$ resonance. Since this state has not been experimentally established, its coupling constants and decay width are not experimentally constrained. Therefore, for each spin-parity assignment the complex effective coupling is fitted to the total cross-section data, with all other parameters kept fixed. Table~\ref{TABII:NS2150} summarizes the parameters for the additional hypothetical $N^*(2150)$ resonance.

%TABLE>>>
\begin{table*}[b]
\centering
\scriptsize
\renewcommand{\arraystretch}{1.18}
\begin{tabular}{ccccccc}
\hline
\hline
Sector
& State or exchange
& $J^P$
& $M-i\Gamma/2$ [MeV]
& $g_{N^*(2150)}$
& $h_{N^*(2150)}$
& $\Lambda_h$ [MeV] \\
\hline
\multirow{4}{*}{Hypothetical baryon}
& \multirow{4}{*}{$N^*(2150)$}
  & $1/2^+$ & \multirow{4}{*}{$2150-i45$} & $0.267-i0.040$ & $0.013$ & $1000$ \\
& & $1/2^-$ & & $0.013+i0.017$ & $0.222$ & $1000$ \\
& & $3/2^+$ & & $0.030+i0.002$ & $0.100$ & $1000$ \\
& & $3/2^-$ & & $-0.027+i0.026$ & $0.028$ & $1000$ \\
\hline
\hline
\end{tabular}
\caption{Input parameters for the hypothetical $N^*(2150)$ resonance used in the numerical calculation. The effective couplings are defined as $g_{N^*(2150)}=g_{\pi NN^*}g_{\phi NN^*}$ and $h_{N^*(2150)}=h_{1\gamma NN^*}g_{\phi NN^*}$. $\Lambda_h$ denotes the cutoff parameter for the baryon exchange.}
\label{TABII:NS2150}
\end{table*}
%TABLE<<<

%FIGURE
\begin{figure}[hbt!]
\centering
\begin{tabular}{cc}
\topinset{(a)}{\includegraphics[width=5.5cm]{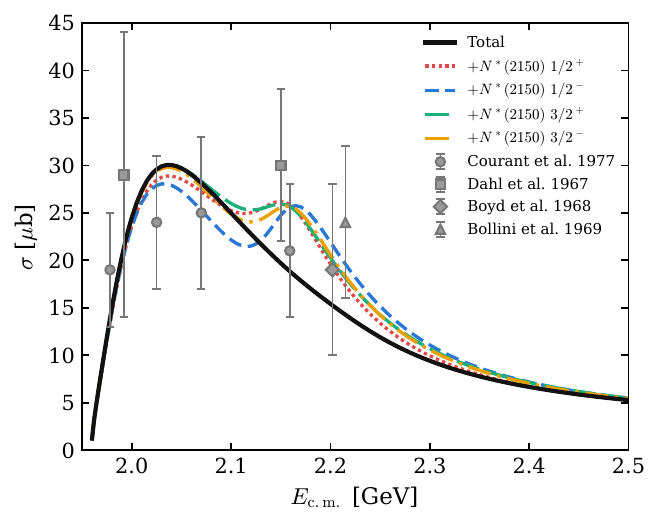}}{-0.4cm}{0.3cm}
\topinset{(b)}{\includegraphics[width=5.5cm]{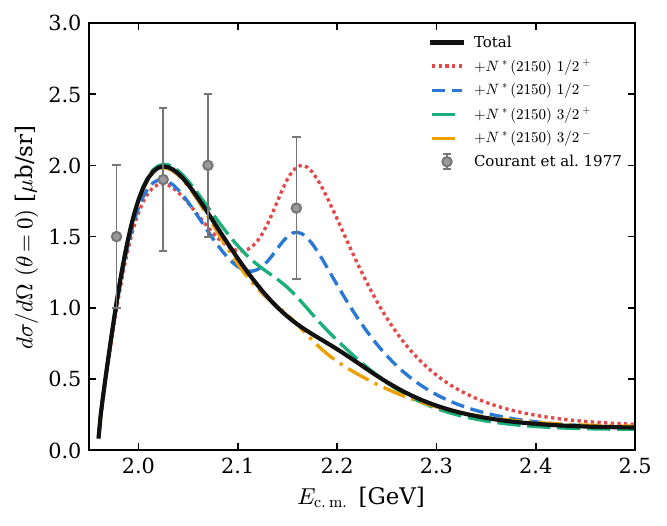}}{-0.4cm}{0.3cm}
\end{tabular}
\caption{(a) Total cross sections and (b) forward differential cross sections $d\sigma/d\Omega$ at $\theta=0$ for the $\pi^-p\to\phi n$ reaction. The results obtained with and without the additional hypothetical $N^*(2150)$ resonance are compared. The experimental data are taken from Refs.~\cite{Courant:1977,Dahl:1967,Boyd:1968,Bollini:1969,Ayres:1974}.}
\label{FIGIV:TCS1}
\end{figure}
%FIGURE

Figure~\ref{FIGIV:TCS1} shows the results including the additional hypothetical $N^*(2150)$ resonance for (a) the total cross section and (b) the forward differential cross section $d\sigma/d\Omega$ at $\theta=0$. Its inclusion lowers $\chi^2$ from $5.2$ to $3.1$, $2.7$, $3.1$, and $3.0$ for $J^P=1/2^+$, $1/2^-$, $3/2^+$, and $3/2^-$, respectively. With two additional parameters, this improvement is not statistically significant, so that the present data accommodate but do not require such a state. The four spin-parity assignments give almost identical total cross sections, whereas the forward cross section for $J^P=1/2^+$ shows a more pronounced peak around $E_{\rm cm}=2.17$ GeV than those for the other assignments. An additional $s$-channel resonance contribution may thus play a role in this energy region, but more precise data are needed to establish it.

\begin{figure}[hbt!]
\centering
\begin{tabular}{c}
{\includegraphics[width=16.0cm]{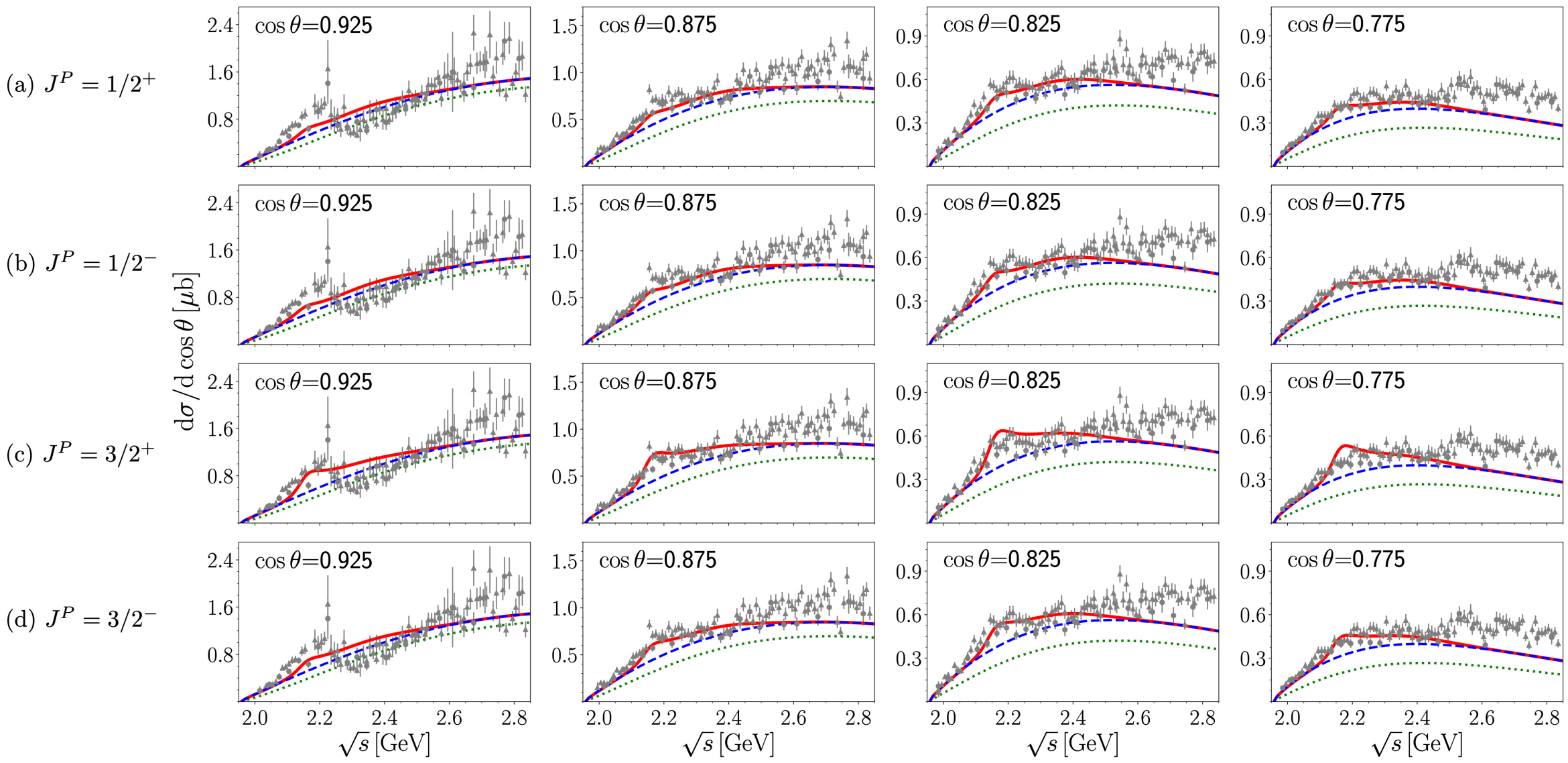}}
\end{tabular}
\caption{Differential cross sections $d\sigma/d\cos\theta$ for the $\gamma p\to\phi p$ reaction as functions of $E_{\rm cm}$. The green dotted and blue dashed curves denote the Pomeron and Born contributions, respectively, from the previous study~\cite{Kim:2021adl}, while the red solid curves include the additional $N^*(1535)$, $N^*(1650)$, $N^*(1895)$, $N^*(2120)$, $N^*(2190)$, and $N^*(2150)$ contributions. Panels (a)--(d) correspond to $J^P=1/2^+$, $1/2^-$, $3/2^+$, and $3/2^-$ for $N^*(2150)$, respectively. The CLAS data are taken from Refs.~\cite{Seraydaryan:2013ija,Dey:2014tfa}.}
\label{FIGIV:shkim}
\end{figure}

The contribution of the $N^*(2150)$ resonance becomes even more evident in the differential cross sections at forward angles. In Fig.~\ref{FIGIV:shkim}, the blue dashed curves represent the Born-term results from our previous study~\cite{Kim:2021adl}, while the red solid curves show the results including the contributions of $N^*(1535)$, $N^*(1650)$, $N^*(1895)$, $N^*(2120)$, $N^*(2190)$, and $N^*(2150)$.
The green dotted curves represent the Pomeron-exchange contribution alone. Panels (a)--(d) correspond to the four spin-parity assignments of the $N^*(2150)$ resonance, $J^P=1/2^+$, $1/2^-$, $3/2^+$, and $3/2^-$, respectively. The prominent peak structure near $E_{\mathrm{cm}}=2.2$ GeV is primarily driven by the $N^*(2150)$ resonance. In particular, the $J^P=3/2^+$ assignment provides the best description of this peak. This combined comparison supports the possibility that the structure around $E_{\rm cm}=2.15$ GeV is associated with additional nucleon-resonance contributions.

%FIGURE>>>
%FIGURE<<<

%-------------------------------------------------
\section{Summary and future perspectives}
\label{sec:summary}
%-------------------------------------------------
We have investigated the reaction $\pi^-p\to\phi n$ within an effective Lagrangian approach. The reaction amplitude was constructed from the $s$-, $u$-, and $t$-channel mechanisms, including the nucleon pole terms, selected nucleon resonances, the possible hidden-strangeness state $P_s(2080)$, and Reggeized meson exchanges. The available total and differential cross-section data were analyzed by using the same set of hadronic amplitudes and phenomenological form factors.

The near-threshold enhancement of the total cross section is found to be strongly affected by subthreshold $N^*$ states that have sizable couplings to the $\phi N$ channel in the vector-meson-baryon coupled-channel picture. As the center-of-mass energy increases, the nonresonant background mechanisms become increasingly important. In particular, the nucleon-exchange contribution provides the dominant smooth background in the total cross section at higher energies, while the Reggeized effective pion exchange governs the forward-angle behavior; the $\rho$ and $b_1$ exchanges are found to be small. The total cross-section data fix the relative sign between the nucleon Born terms and the $1/2^-$ amplitudes, but not the signs of the smaller amplitudes, which leaves the forward differential cross section above $E_{\rm cm}\approx2.1$ GeV uncertain. The possible $P_s(2080)$ contribution is included consistently with the hidden-strangeness molecular scenario; however, with the present choice of parameters, it does not by itself account for the localized structure observed around $E_{\rm cm}=2.15$ GeV.

To examine whether this structure can be explained by known resonances in this energy region, we included the PDG-listed $N^*(2120)$ and $N^*(2190)$ states. With the relative signs fixed by the data, the model including these states already describes the total cross-section data ($\chi^2=5.2$ for eight points). We nevertheless introduced an additional hypothetical $N^*(2150)$ state and tested four spin-parity assignments, $J^P=1/2^\pm$ and $3/2^\pm$, phenomenologically. The inclusion of this state lowers $\chi^2$ to $2.7$--$3.1$ for all four assignments, which is not a significant improvement for two additional parameters: the present pion-induced data accommodate but do not require it. To further test this interpretation, we included the same resonance contributions in $\phi$-meson photoproduction, $\gamma p\to\phi p$, which shares the same $\phi NN^*$ vertex with the pion-induced reaction. The inclusion of these resonance contributions also improves the description of the photoproduction data near the corresponding energy. Taken together, the two production channels leave open the possibility that the structure near $E_{\rm cm}=2.15$ GeV is associated with a missing nucleon resonance coupled to the $\phi N$ channel, although the pion-induced data alone do not establish it.

At the same time, the present analysis does not allow a unique determination of the spin and parity of the possible $N^*(2150)$ state. The available pion-induced data are limited in statistics and angular coverage, and several spin-parity assignments can lead to comparable descriptions of the cross-section data. Therefore, the resonance interpretation should be regarded as a plausible scenario rather than a definitive identification. More exclusive observables are needed to distinguish the resonance contribution from nonresonant hadronic background mechanisms.

Future high-statistics measurements of $\pi^-p\to\phi n$ near threshold, such as the planned J-PARC E95 experiment~\cite{Ishikawa:2026}, would be particularly valuable. Differential cross sections over a wide angular range can clarify the relative importance of $s$-, $u$-, and $t$-channel amplitudes, while spin-density matrix elements in different polarization frames can constrain the spin structure of the production mechanism. Such measurements would help separate natural- and unnatural-parity exchange contributions from possible $s$-channel resonance effects. They would also provide a direct test of hidden-strangeness baryon dynamics and help determine whether the enhancement around $E_{\rm cm}=2.15$ GeV originates from a missing $N^*$ resonance, from the $P_s$-type hidden-strangeness component, or from nonresonant coupled-channel effects.
%-------------------------------------------------
\section*{Acknowledgments}
%-------------------------------------------------
This work was supported by the National Research Foundation of Korea (NRF) grant funded by the Korean government under Grants No. RS-2026-25616630, RS-2025-16065906, RS-2026-25611774 (D.Y.L. and S.i.N.), RS-2021-NR060129 (S.H.K.), and RS-2024-00436392 (J.K.A.). A.M.T. and K.P.K. thank CNPq (K.P.K.: Grants No. 407437/2023-1 and No. 306461/2023-4; A.M.T.: Grant No. 304510/2023-8) and FAPESP (A.M.T.: Grant number 2025/20068-6) for their support.
%-------------------------------------------------
%-------------------------------------------------

%-------------------------------------------------
%-------------------------------------------------

%(^o^)
\end{document}